\documentclass[proof]{WileyASNA-v1}

\articletype{Original Articles}%

\received{16 September 2026}
\revised{06 December 2026}
\accepted{XXX}

\begin{document}

\title{On the Photometric Variability of the Pre-Main Sequence Binary System KK Oph}

\author[1]{Mario E. van den Ancker}

\authormark{M.E. van den Ancker}

\address[1]{\orgdiv{European Southern Observatory}, 
\orgname{Karl-Schwarzschild-Str. 2}, 
\orgaddress{\state{D--85748 Garching bei M\"unchen}, \country{Germany}}}

\corres{Mario van den Ancker \email{mvandena@eso.org}}

\abstract{We present an analysis of archival optical photometry of the young binary system KK~Oph over the period 1977--2025, including new high-cadence TESS photometry. The combined light of the system displays irregular brightness variations on time-scales from hours to months, with an observed range of $\Delta V=3.46$~mag. In addition, the mean system brightness shows a possible long-term modulation on a time-scale of approximately 11.2 years. During the short- and long-term variations the system becomes redder as it fades, followed by a reversal towards bluer colours in the deepest minima, characteristic of UX~Orionis-type variability. A simple model including variable extinction toward the Herbig~Ae primary, constant light from the G-type companion, and a scattered-light component reproduces the observed colour reversal. The results support a picture in which small-scale ($10^{-3}$--$10^{-1}$~au), inhomogeneous dust structures in the atmosphere of the circumprimary disk (inclined by approximately $70^\circ$ to the line of sight) produce the short-term UXOR-like events, while the tentative decade-scale modulation may reflect a slowly changing mean extinction column associated with a warped or precessing inner disk. Continued photometric monitoring is required to establish whether this long-term modulation is genuinely periodic.}


\jnlcitation{\cname{%
\author{M.E. van den Ancker}}, 
(\cyear{2026}), 
\ctitle{On the Photometric Variability of the Pre-Main Sequence Binary System KK Oph}, 
\cjournal{Astron. Nachrichten}, \cvol{2026;00:1--12}.}

\fundingInfo{The authors have nothing to report}

\maketitle

\section{Introduction}

UX Orionis stars constitute a subgroup of pre-main-sequence Herbig Ae/Be stars (HAeBes) characterized by irregular, often large-amplitude optical variability on time-scales ranging from days to months. Their fading events are generally attributed to transient obscuration of the stellar photosphere by clumps or filaments of circumstellar dust in systems viewed at relatively high inclination angles \citep{Grinin1988,Bibo1991,Grinin1991,Natta2000}. During moderate declines, increased extinction causes the stars to become fainter and redder, whereas during deep minima their colours often become bluer again because scattered light from the circumstellar environment, which is less strongly attenuated than the direct stellar emission, begins to dominate the observed flux \citep{Grinin1988,Grinin1994,Dullemond2003}. The associated increase in linear polarization during minima provides additional evidence that the UXOR phenomenon is caused primarily by variable circumstellar extinction rather than by intrinsic changes in stellar luminosity \citep{Grinin1991,Oudmaijer2001}. The obscuring material is commonly associated with the upper layers of a puffed-up inner disk rim near the dust sublimation radius, and UXOR variability is consequently expected preferentially in highly inclined, self-shadowed disk geometries \citep{Dullemond2003,Meeus2001}. This association should, however, be regarded as a trend rather than a strict geometrical requirement. Deep UXOR-like fades have also been observed in systems whose disks are not necessarily viewed close to edge-on \citep[e.g. CO Ori; ][]{Davies2018}, implying that the occulting material can arise from dust elevated well above the nominal disk plane. Moreover, Herbig Ae/Be stars are intrinsically variable over a wide range of time-scales, irrespective of disk inclination, owing in part to accretion-related and disk-structure variability \citep[e.g.][]{Mendigutia2013}. UXOR behaviour should therefore be viewed as an additional extinction-driven component superimposed on this more general variability, rather than as its sole origin.

In a study of variable stars in Scorpio and Ophiuchus, \cite{Swope1928} discovered strong ($\Delta m \approx 1$ magnitude) light variations in the emission-line star KK~Oph (Hen~3-1346, AS~220; R.A. (J2000) = $17^{\rm h}10^{\rm m}08.11^{\rm s}$, Dec. (J2000) = $-27^\circ15'19.0''$). KK~Oph is located at the edge of the dark cloud Barnard~59, part of the Pipe nebula, which also contains a number of other H$\alpha$ emission-line stars. This small star-forming cloud is likely associated with the Sco~OB2-2 complex \citep{Damiani2019}. Although earlier authors debated whether KK~Oph is truly associated with Barnard~59 \citep[e.g.][]{Herbig2005}, the Gaia DR3 distance of KK~Oph, approximately 163--170~pc \citep{Gaia2023}, is consistent with the latest distance estimate for the nebula, $163\pm5$~pc \citep{Dzib2018}.

\cite{Herbig1960} included KK~Oph in his original list of Be-type stars associated with nebulosity, now commonly referred to as Herbig Ae/Be stars. A more detailed study was carried out by \cite{deWinter1990}, who found evidence for a gaseous envelope containing regions of both low density and warm and cold dust, probably distributed in a disk-like geometry. Based on its photometric and polarimetric behaviour, \cite{Oudmaijer2001} first classified KK~Oph as a UX Orionis type variable, providing further evidence for a complex circumstellar environment. Subsequent interferometric observations confirmed the presence of a highly inclined circumstellar structure. \cite{Leinert2004} and \cite{Kreplin2013} inferred an inclination of approximately $70^\circ$ with respect to the line of sight. The interferometric emission was modelled using a compact inner disk or ring together with a more extended envelope, indicating that the circumstellar environment is not adequately described by a geometrically thin, axisymmetric disk alone \citep{Kreplin2013}.

It was not until the 1980s that KK~Oph was found to be a binary system with a projected separation of $1.60$ arcsec, corresponding to approximately $260$~AU at a distance of $163$~pc \citep{Herbig1988,Leinert1997,Pirzkal1997,Perrin2006,Cugno2023}. Spatially resolved spectroscopy of both components has shown that the system consists of a reddened A6 emission-line star and a mid-G-type T Tauri companion \citep{Herbig2005,Carmona2007}. \cite{Carmona2007} found that both components are coeval, with a common age of approximately 7~Myr. Further evidence for a joint formation history was provided by \cite{Kreplin2013}, who showed that the orbit of the companion and the spatially resolved disk around the primary are approximately coplanar. Both components appear to remain actively accreting, with estimated accretion rates of $5\times10^{-7}$ and $1.2\times10^{-8}$~$M_\odot\,{\rm yr}^{-1}$, respectively \citep{Blondel2006,GarciaLopez2006}. Spatially resolved submillimetre observations indicate that the disk around the primary contains approximately three times more dust than the disk around the secondary, and also show evidence for large-scale asymmetries in the outer disk of the primary \citep{Panic2021}.

The combined photometry of KK~Oph was briefly discussed by \cite{Herbst1999}, who found that the system varied by more than two magnitudes. \cite{Herbig2005} noted year-to-year changes in the mean brightness and suggested that the complex $BVR$ variability might require both components to be variable. However, the Gaia DR3 catalogue lists $G=12.00$ for the primary and $G=13.18$ for the secondary \citep{Gaia2023}, implying that -- at least at the epochs represented by the Gaia photometry -- the combined optical light is dominated by the primary. At longer wavelengths, the companion is still 1.15 magnitudes fainter than the primary in the near-infrared, while the difference decreases to about 0.95 magnitudes at mid-infrared wavelengths \citep{Perrin2006}.

No detailed analysis of all available photometry on KK~Oph has yet been published. In this paper, we assemble optical measurements obtained between 1977 and 2025 and investigate the temporal and colour-dependent behaviour of the unresolved binary. We test whether the variations are consistent with variable circumstellar extinction, quantify the evidence for a possible long-term modulation, and discuss the implications for the geometry and dynamical evolution of the disk around the Herbig Ae primary.
\begin{figure*}[htbp]
\centerline{\includegraphics[width=16.0cm,angle=0]{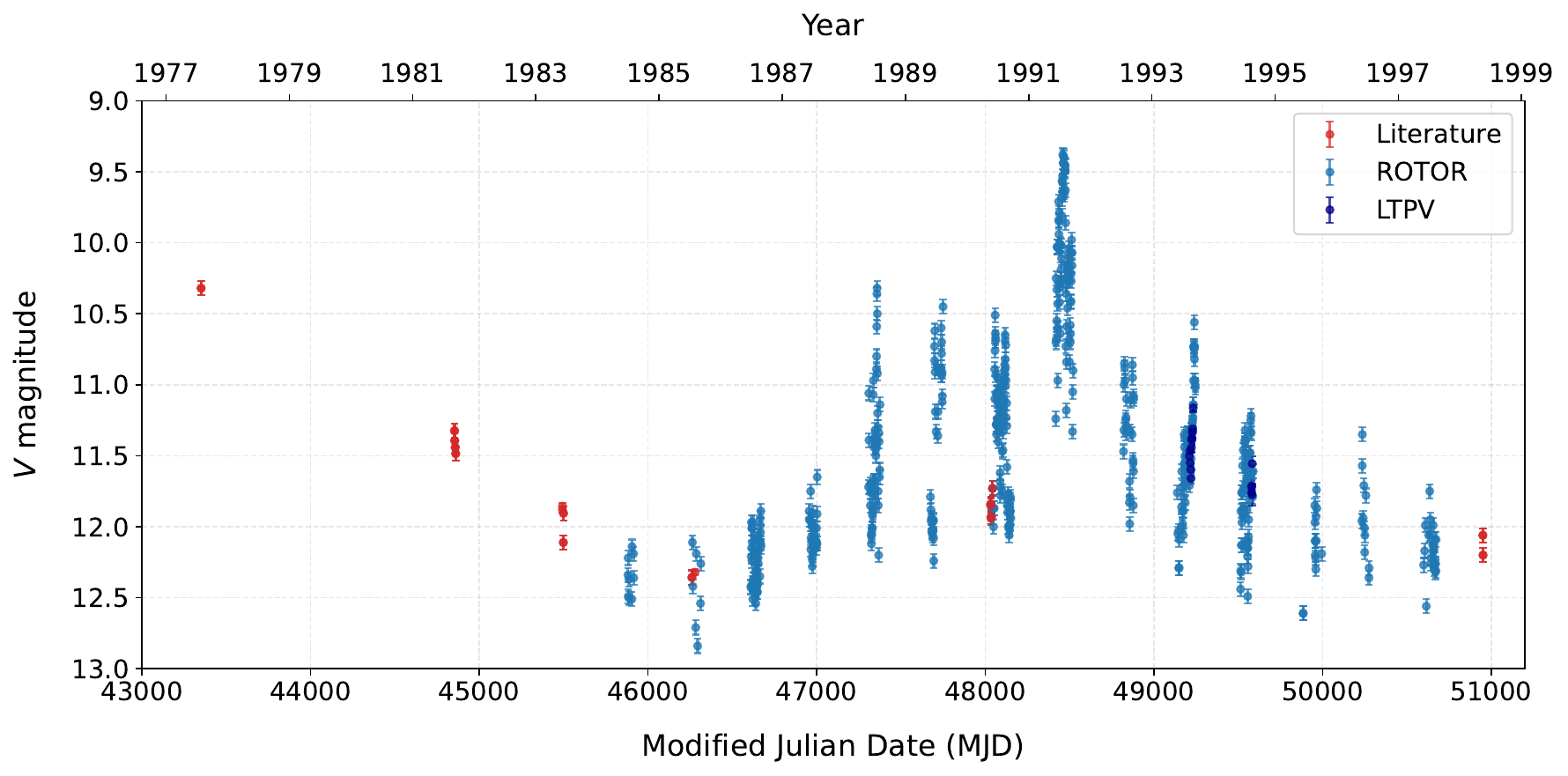}}
\centerline{\includegraphics[width=16.0cm,angle=0]{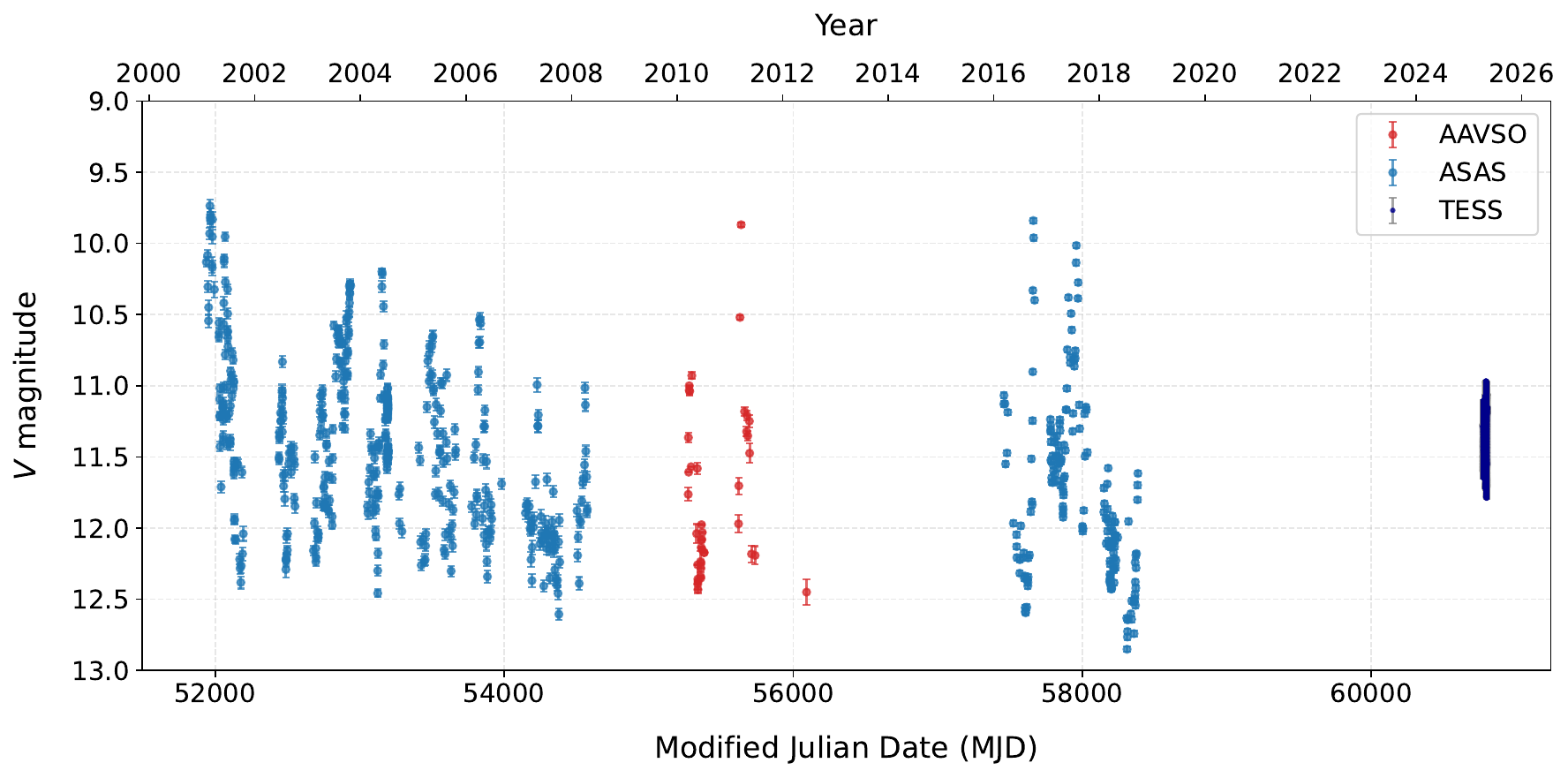}}
\caption[]{$V$-band lightcurve of KK~Oph spanning the periods 1977--1999 (top) and 2001--2025 (bottom).}
\label{fig1}
\end{figure*}

\section{Observations}

\subsection{Photometric data}

Over the last 48 years, KK~Oph has been observed photometrically by a range of individual authors and surveys. Of particular note are the data sets obtained by the ESO ``Long Term Photometry of Variables'' (LTPV) group using the Str\"omgren Automatic Telescope at La Silla Observatory \citep{Manfroid1991,Manfroid1995,Sterken1993,Sterken1995}, as well as the data set obtained as part of the ROTOR programme at Mt.~Maidanak Observatory \citep{Shevchenko1989,Herbst1999}. These historical data sets were supplemented with individual measurements compiled from the literature \citep{Bastian1979,Covino1992,Oudmaijer2001,deWinter2001}. More recent CCD photometry was obtained from the ASAS-3 and ASAS-SN surveys \citep{Pojmanski1997,Kochanek2017}, and from the AAVSOnet Epoch Photometry Database\footnote{\tt https:{\textbackslash\textbackslash}archive.aavso.org}. A high-quality (12784 data points, with a typical photometric error of only 0.003 magnitudes) photometric data set on KK~Oph (TIC~24378780) was also obtained recently by the TESS satellite \citep{Ricker2015}, which we analyse for the first time here. Individual Gaia epoch photometry is not available in Gaia DR3 and is therefore not included in the current study.
\begin{table*}[htbp]
\caption{Summary of the photometric data sets used in this work.}
\label{tab:data}
\begin{tabular}{lcccclll}
\hline
Source & Years & $N$ & Bands & Typical error & Aperture Radius & Selection\\
\hline
ROTOR & 1984--1997 & 530 & $UBVR_{\rm J}$ & 0.01 ($BVR_{\rm J}$) / 0.04 ($U$) & $7.5''$ & All data\\
ESO-LTPV & 1991--1998 & 32 & $uvby$ & 0.01 & $7.5''$ &  $\sigma_y < 0.02$\\
Literature & 1977--1998 & 18 & $UBV(RI)_{\rm C}$ & 0.02 & $7.5''$ & $\sigma_V < 0.05$\\
ASAS-3 & 2000--2011 & 478 & $V$ & 0.04 & $22.5''$ & A-grade data only\\
AAVSO & 2010--2012 & 42 & $UBVRI$ & 0.03 & -- & $\sigma_V < 0.05$, $UBV$ only\\
ASAS-SN & 2016--2018 & 179 & $V$ & 0.02 & $16.0''$ & $\sigma_V < 0.05$\\
TESS & 2025 & 12784 & $T$ & 0.003 & $31.5''$ & $\sigma_V < 0.01$\\
\hline
\end{tabular}
\end{table*}

An overview of the employed photometric data is given in Table~\ref{tab:data}. For each source, we list the time interval, number of measurements, photometric passbands, aperture radius, typical uncertainty, and any sub-selection performed on the original data set. All data used here include both stellar components. For the ASAS data we selected the three pixel diameter photometric measurements, corresponding to an aperture with radius $22.5''$. The TESS photometric pipeline gives the results integrated over $3 \times 3$ pixels (with an individual pixel having a size of 21$''$). We note that -- apart from the KK~Oph binary system itself -- the brightest star in the Gaia DR3 catalogue \citep{Gaia2023} within a $40''$ radius has $G$ = 15.9. Hence we do not expect the photometry to contain a significant contribution from nearby stars.

\subsection{Homogenization and quality control}

The measurements were transformed, when needed, from their native systems to the Johnson $UBVR$ system using the transformations of \cite{Bessell1979} for Cousins $(RI)_c$ photometry, \cite{Harmanec2001} for Str\"omgren $uvby$ data, and \cite{Stassun2018} for the TESS measurements. Because the source is both strongly variable and significantly reddened, these transformations should be regarded as approximate. They may also be affected by emission lines, especially in broad-band filters, and by the fact that the colour terms themselves change as the primary is obscured.

For the analysis presented below, only measurements of good quality were retained, either by inspecting quality flags in the original data products, or performing a sub-selection which omitted high-uncertainty data-points from each data set. The exact quality control criteria for each sub-sample are detailed in Table~\ref{tab:data}. The final data set contains 14063 measurements. However, the number of measurements per year is not uniform, and the temporal sampling is strongly seasonal. Consequently, parameters such as the observed range within a given year are not necessarily the full intrinsic range of the source.

All observations were obtained with apertures sufficiently large to include both components of the binary. The resulting light curves therefore describe the unresolved combined flux of the system. In the optical, the variable component is expected to be dominated by the Herbig Ae primary, but the companion and any scattered light contribution or extended emission may dilute the observed variability.

\section{Temporal Behaviour of the Combined Light}

\subsection{Long-term light curve}
\begin{figure*}[htbp]
\centerline{\includegraphics[width=16.0cm,angle=0]{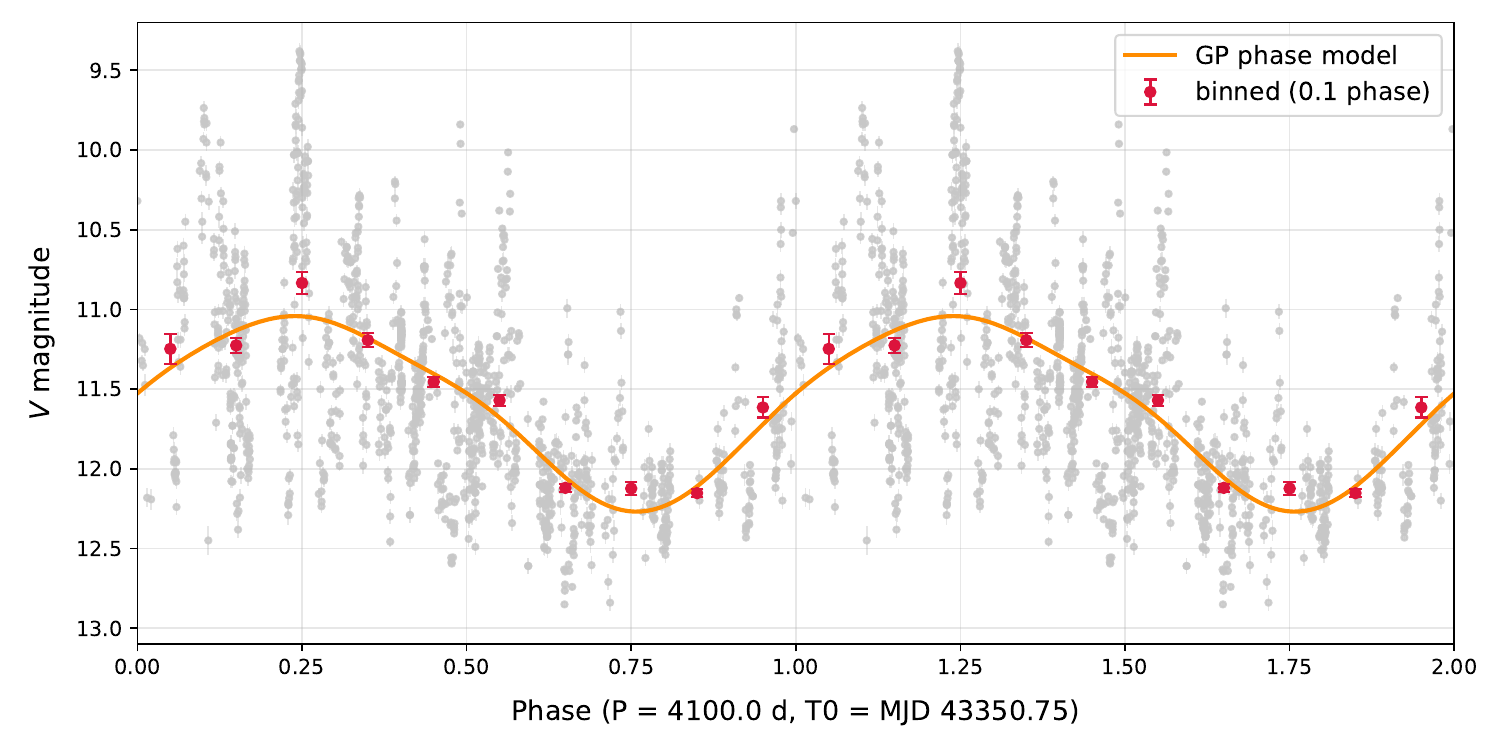}}
\caption[]{$V$-band phase curve of the KK~Oph using a period of 4100 days. Shown are the original data points (light gray), the data points binned to 0.1 phase bins (red) and a Gaussian-Process interpolation between these binned data points (orange curve).}
\label{fig2}
\end{figure*}
Figure~\ref{fig1} shows the resulting $V$-band light curve from 1977 to 2025. The system varies between $V=9.38$ in July 1991 (MJD 48458.74) and $V=12.84$ in August 1985 (MJD 46293.56). An essentially equally faint state, $V=12.83$, was observed in July 2018 (MJD 58310.09). The full observed range is therefore approximately $\Delta V=3.46$ mag. 
The light curve displays an apparent long-term modulation (cf. Fig.~\ref{fig1}), with broad minima near MJD 46100, 50200, and 54300. The separation between these minima is $\sim$4100 days. Given the long period of this modulation we analysed a binned version of the data, averaging the individual photometric measurements in phase bins corresponding to 0.1 of the tentative 4100 day possible long-term modulation. The resulting phase curve (Fig.~\ref{fig2}) shows a roughly sinusoidal variation with phase with peak-to-peak amplitude of 1.3 magnitudes. We conclude that a period of approximately 4100 days, or 11.2 years, provides a useful descriptive representation of the long-term trend seen in the data, but the evidence for strict periodicity is presently tentative because fewer than four cycles are sampled and the individual cycles may differ in shape and amplitude.

As noted above, the total variability range of approximately $\Delta V=3.46$ magnitudes is much larger than the roughly 1.3 magnitude long-term modulation noted above. Therefore shorter-term variability is present in the data, and in fact dominates the observed variability in the data. A generalized Lomb--Scargle periodogram of the complete data set does not reveal a statistically significant coherent period with time scales from one day to five years. This result rules out a dominant stable sinusoidal signal in the analysed data, but it does not exclude transient or quasi-periodic phenomena. In particular, individual occulting structures may recur on the local orbital time-scale without producing a stable period in a 48-year combined data set. In the following sub-section we will analyse the observed short-term variability in greater detail.

\subsection{Short-term variability}
\begin{table}[htbp]
  \caption{Individual absorption events identified in the $V$-band light-curve of KK~Oph. Listed are the Event ID, the MJD for the middle of the event, the duration of the event in days, the depth in magnitudes, the number of data points in the event, and the data source.}
\label{tab:AbsorptionEvents}
\tabcolsep0.08cm
\begin{tabular}{ccccrl}
\hline
ID \# &  MJD$_{\rm mid}$ & Dur. [days] & Depth [mag] & N$_{\rm P}$~ & Source\\
\hline
     ~1  &  46984.27  &   37.92 &   1.14   &   20 &  ROTOR   \\
     ~2  &  47336.43  &   16.54 &   1.50   &   31 &  ROTOR   \\
     ~3  &  47729.16  &   20.33 &   0.91   &   15 &  ROTOR   \\
     ~4  &  48074.67  &   16.98 &   0.84   &   26 &  ROTOR   \\
     ~5  &  48104.60  &   ~7.45 &   1.10   &   16 &  ROTOR   \\
     ~6  &  48481.51  &   ~6.65 &   1.79   &   16 &  ROTOR   \\
     ~7  &  48502.56  &   10.60 &   0.86   &   10 &  ROTOR   \\
     ~8  &  49219.49  &   ~7.99 &   0.99   &   10 &  LTPV    \\
     ~9  &  49220.63  &   24.23 &   0.87   &   28 &  LTPV    \\
     10  &  49557.63  &   11.36 &   1.24   &   24 &  LTPV    \\
     11  &  52042.04  &   26.63 &   1.26   &   18 &  ASAS-3  \\
     12  &  52715.06  &   39.93 &   0.91   &   11 &  ASAS-3  \\
     13  &  53122.72  &   15.05 &   1.99   &   10 &  ASAS-3  \\
     14  &  53454.95  &   40.47 &   1.40   &   11 &  ASAS-3  \\
     15  &  53631.72  &   48.98 &   1.13   &   10 &  ASAS-3  \\
     16  &  54180.46  &   26.05 &   1.37   &   14 &  ASAS-3  \\
     17  &  54260.76  &   38.55 &   1.11   &   12 &  ASAS-3  \\
     18  &  57595.34  &   32.28 &   2.04   &   31 &  ASAS-SN \\
     19  &  57871.09  &   23.66 &   1.25   &   19 &  ASAS-SN \\
     20  &  57936.50  &   24.28 &   1.30   &   11 &  ASAS-SN \\
     21  &  57995.78  &   37.15 &   2.00   &   10 &  ASAS-SN \\
     22  &  58191.12  &   ~9.46 &   0.79   &   13 &  ASAS-SN \\
     23  &  60775.31  &   ~0.57 &   0.49   &  473 &  TESS    \\
     24  &  60777.02  &   ~1.27 &   0.54   & 1016 &  TESS    \\
     25  &  60778.16  &   ~0.58 &   0.35   &  422 &  TESS    \\
     26  &  60778.74  &   ~0.20 &   0.26   &  146 &  TESS    \\
     27  &  60780.30  &   ~0.39 &   0.23   &   84 &  TESS    \\
     28  &  60781.14  &   ~0.52 &   0.39   &  369 &  TESS    \\
     29  &  60789.15  &   ~0.86 &   0.57   &  896 &  TESS    \\
     30  &  60792.19  &   ~2.14 &   0.75   & 1882 &  TESS    \\
     31  &  60795.77  &   ~1.29 &   0.66   & 1073 &  TESS    \\
     32  &  60797.85  &   ~0.78 &   0.79   &  815 &  TESS    \\
     33  &  60798.94  &   ~0.21 &   0.51   &  185 &  TESS    \\
\hline
\end{tabular}
\end{table}

\begin{figure*}[htbp]
\centerline{\includegraphics[width=16.0cm,angle=0]{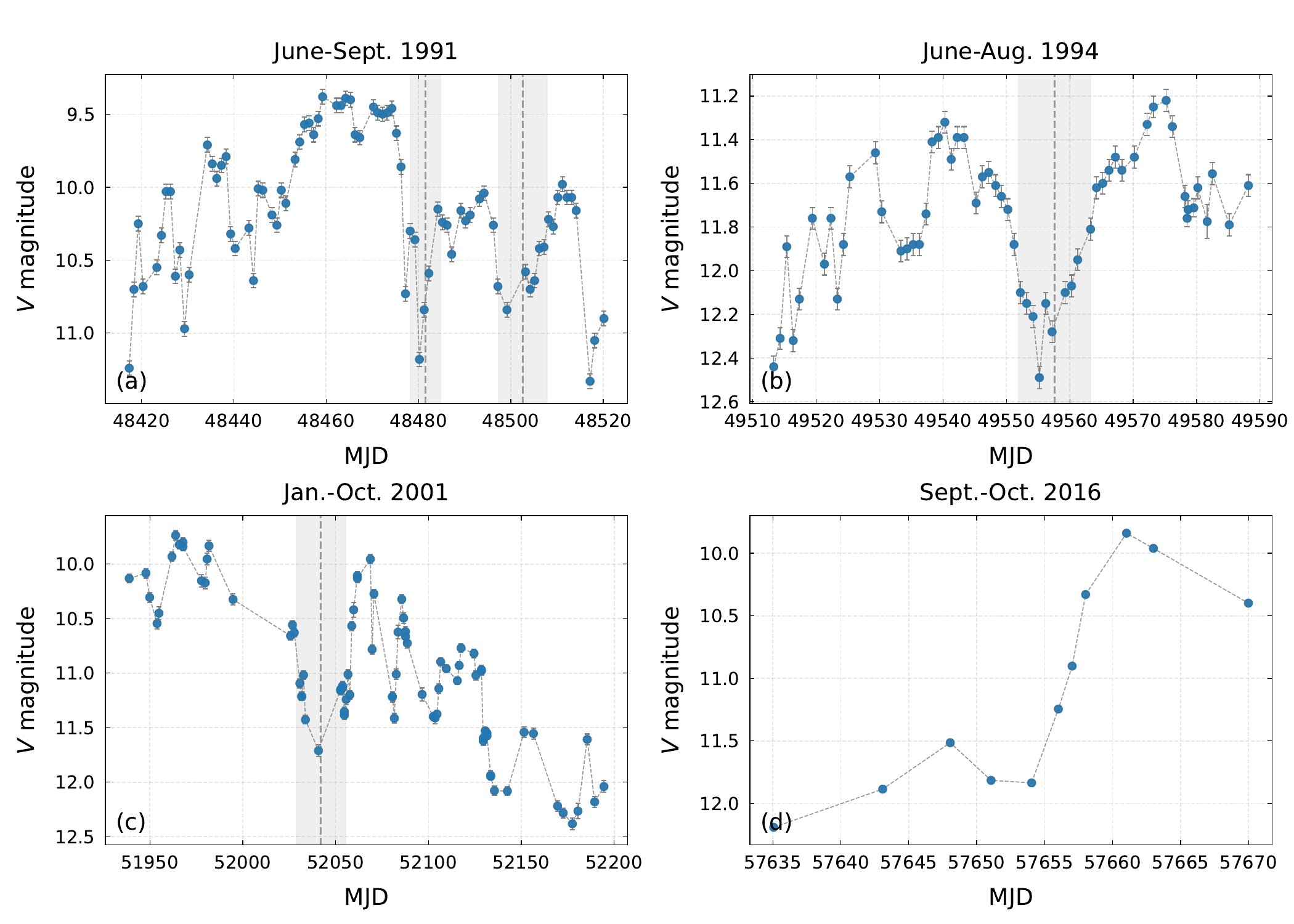}}
\caption[]{Detail of the $V$-band lightcurve of KK~Oph showing the 
  short-term changes over: (a) the period June--Sept. 1991, (b) June--August 1994, (c) Jan.--Oct. 2001, (d) Sept.--Oct. 2016. The dark-grey dashed line and the light-gray area show the mid-point and FWHM duration of the identified absorption events.}
\label{fig3}
\end{figure*}

\begin{figure*}[htbp]
\centerline{\includegraphics[width=14.0cm,angle=0]{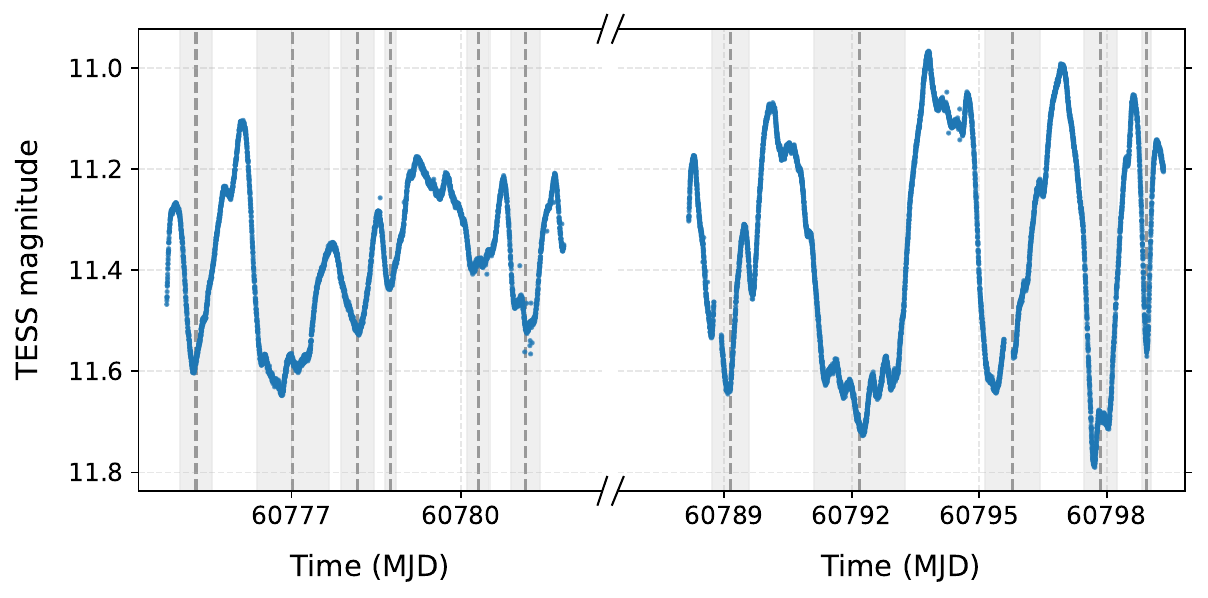}}
\caption[]{TESS light-curve of KK~Oph covering the period April 11--May 3, 2025 (blue data points). The dark-grey dashed line and the light-gray area show the mid-point and FWHM duration of the identified absorption events.}
\label{FigTESS}
\end{figure*}

Superimposed on the long-term modulation noted above, we note many irregular variations on time-scales from less than one day to several months (Fig.~\ref{fig3}). On some occasions, the brightness changes by approximately two magnitudes within two weeks. The high sampling of the TESS data set (with a cadence of only 2 minutes) also allows us to probe the photometric variability on much shorter time-scales than is possible with the other data. From the TESS light-curve (Fig.~\ref{FigTESS}) we note that although in some cases low-amplitude ($\sim$0.05 mag) flickering occurs on very short (minute) time-scales, the larger-amplitude variability shows a coherent pattern on time-scales of hours to days. The amplitude of this slower variability varies, but on some occasions the star is seen to vary by up to 0.8 magnitudes within a few hours. We note, however, that KK~Oph did not display very large amplitude short-term variations (such as were seen in June-Aug. 1994 or Sept.-Oct. 2016; Fig.~\ref{fig3}) in the relatively short overall time period covered by the TESS data set.

As was found for intermediate time-scale variations for the ROTOR, LTPV and ASAS data, a generalized Lomb--Scargle periodogram of the TESS data, searching for periods between 0.05 days and 6 days did not reveal any statistically significant peaks in the periodogram, ruling out a strictly periodic signal on time-scales expected for stellar rotation. However, it does not exclude the presence of transient or quasi-periodic phenomena on these short time scales

In spite of this lack of strict periodicity, we note that, on many occasions, the star appears to show distinct coherent dimmings on a typical time-scales of weeks superimposed on shorter stochastic variations as well as a longer-term trend (cf. the July 1994 event shown in Fig.~\ref{fig3}b). We have systematically searched in our data set for such absorption events. After removing the long-term trend in the data we looked for coherent patterns of a minimum of 10 consecutive data points within a given running time interval more than 3$\sigma$ below the median value of all data in the time interval. To avoid spurious events due to the uneven sampling of the data, we excluded very short events (which could be caused by a single night with many measurements), as well as very long events ($>$ 50 days), which may be affected by long gaps in the data. Given the vastly different cadence and time coverage of the data sets, this search was run with different parameters for the ROTOR, LTPV and ASAS data sets, where we used a running time window of 100 days and excluded events shorter than one day, and the TESS data set, which was searched for events between 0.05 and 3 days using a running time window of 6 days.

This procedure resulted in a list of 33 individual absorption events. The light curve for each event was also inspected visually to verify that these indeed correspond to discrete features seen in the data. For each identified absorption event we then determined the mid-point by linear interpolation between the times of the data-points, the duration (FWHM) and depth. These values are given in Table~\ref{tab:AbsorptionEvents}. Event durations in the ROTOR, LTPV and ASAS data sets range from 7.5 to 49.0 days, with amplitudes ranging from 0.79 to 2.04 magnitudes, whereas in the TESS data they range from 0.20 days (or 4.8 hours) to 2.15 days, with an amplitude from 0.23 to 0.79 magnitudes.

\begin{figure}[hbtp]
\centerline{\includegraphics[width=8.5cm,angle=0]{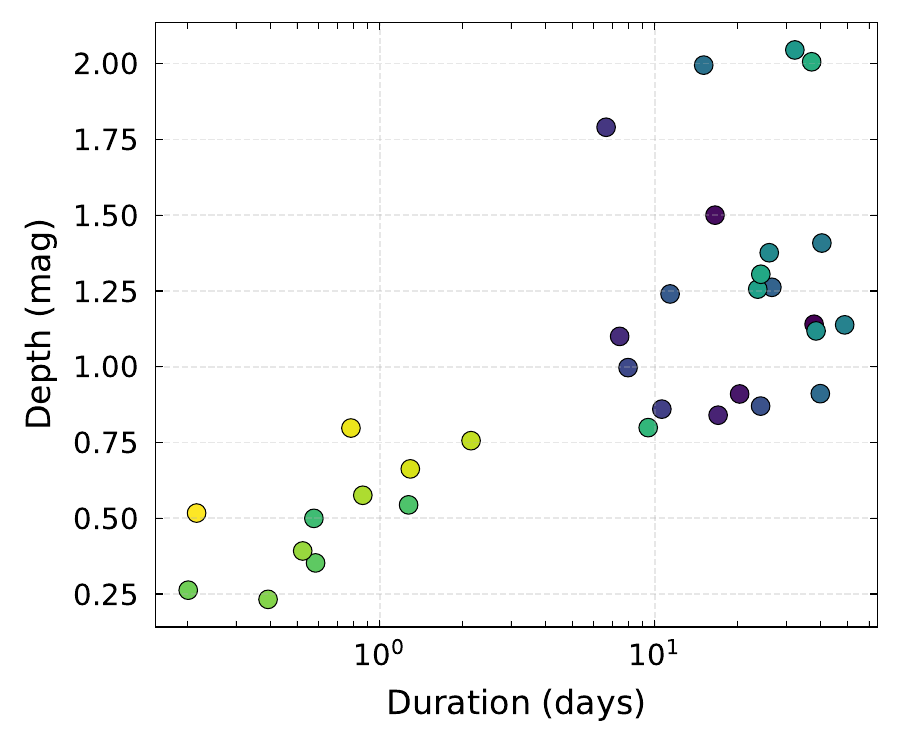}}
\caption[]{Plot of duration versus depth of absorption events. The color of the plot symbol corresponds to the event ID given in Table~\ref{tab:AbsorptionEvents}, with lighter-coloured symbols indicating later events. For short period ($<$ 3 days) there is clear correlation between the duration and amplitude of the individual absorption events, whereas longer events can have a large spread in amplitude.}
\label{figX}
\end{figure}

Plotting the event duration against the amplitude (Fig.~\ref{figX}) shows that for the shortest duration events ($<$ 3 days), there appears to be a good correlation between the duration and the amplitude of the absorption events, with shorter dimming events being in general less deep than longer events. The longer duration absorption events ($>$ 5 days) are characterized by a much larger level of scatter in their depth, although long-duration events with amplitudes smaller than 0.75 magnitudes appear absent in our diagram. However, we note that the duration of the TESS observing campaign of the KK~Oph field was not long enough to discover events longer than a few days, and that the sampling and photometric accuracy of the other data sets likely prevented such low-amplitude, long-period events to have been detected by our procedure.

Given the sparse sampling of the observational data over the full time span covered by the photometry, it is certain that the 33 individual absorption events which we have identified here comprise only a small fraction of the true number of such events. We can obtain some idea of the incompleteness by extrapolation from the TESS data set, which has uninterrupted time coverage with high cadence and fidelity over two individual observing windows (MJD 60774.795--60781.818 and MJD 60788.168--60799.333). In the 18.2 days covered by these measurements, we identified 11 individual absorption events (cf. Table~\ref{tab:AbsorptionEvents}), or 0.5 absorption events per day. Photometry with a typical sampling of one measurement per night, such as was done in the ROTOR or ESO LTPV programmes, is near certain to miss many of these events.

\subsection{Evolution of the variability amplitude}
\begin{figure*}[hbtp]
\centerline{\includegraphics[width=13.0cm,angle=0]{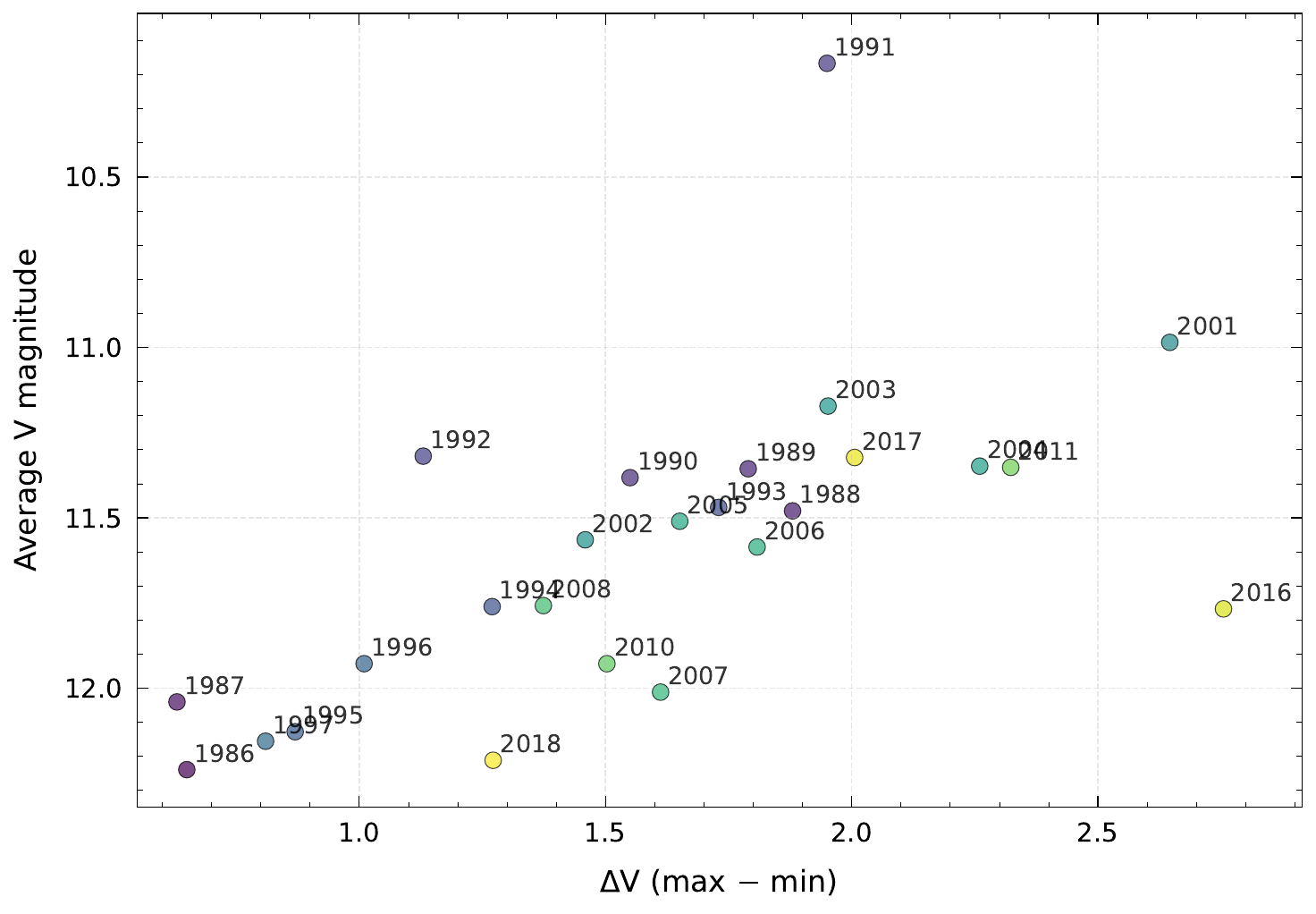}}
\caption[]{Yearly average $V$-band magnitude versus spread in measured 
$V$-band magnitudes in the time period 1986--2018. Only data corresponding
  to time periods in which more than 20 measurements and spanning a time period
  of more than one month were obtained are shown here. The amplitude of 
the variations decreases as the system gets fainter. 
The data point from the 1991 observing season, when the system went to an
unusually bright state without returning to fainter magnitudes, is a clear outlier
in the observed trend of decreasing variations with decreassing brightness.}
\label{fig4}
\end{figure*}

The rich set of photometric data observed over the last 48 years allows the temporal evolution of the variability amplitude to be investigated. For each year containing at least 20 measurements, we thus calculate the peak-to-peak range,
\[
\Delta V_{\rm yr}=V_{\rm max}-V_{\rm min}.
\]

As shown in Fig.~\ref{fig4}, the measured variability amplitude is not constant. It is smaller than 0.7 magnitudes during some faint seasons, such as 1986, and exceeds two magnitudes during years in which the star was at its brightest, including 2001 and 2016. The largest observed ranges occur near epochs of high mean brightness.

The apparent reduction in amplitude during faint states can have several contributions. A constant or slowly varying component, such as emission from the secondary, may dilute changes in the primary. Alternatively, a possible scattered-light component can become relatively more important as the direct stellar flux is suppressed. Our data do not directly allow to distinguish between these two scenarios. We note, however, that a strong scattered-light contribution should result in a steep increase in the degree of linear polarization of the light during deep minima, whereas the polarization degree should remain constant if the light from the companion dominates the total flux during deep minima.

In the plot of the annual average $V$-band magnitude versus the observed peak-to-peak range, $\Delta V$, the 1991 season is a notable outlier. During this year the system reached an unusually bright state without returning to the fainter level suggested by interpolation between the surrounding seasons. The detailed light curve nevertheless resembles the ordinary short-term UXOR-like variability seen in other years. This suggests that the 1991 event may have resulted from an unusually low average extinction column rather than from a qualitatively different variability mechanism.

\section{Colour--Magnitude Diagrams}
\begin{figure*}[htbp]
\centerline{\includegraphics[width=15.0cm,angle=0]{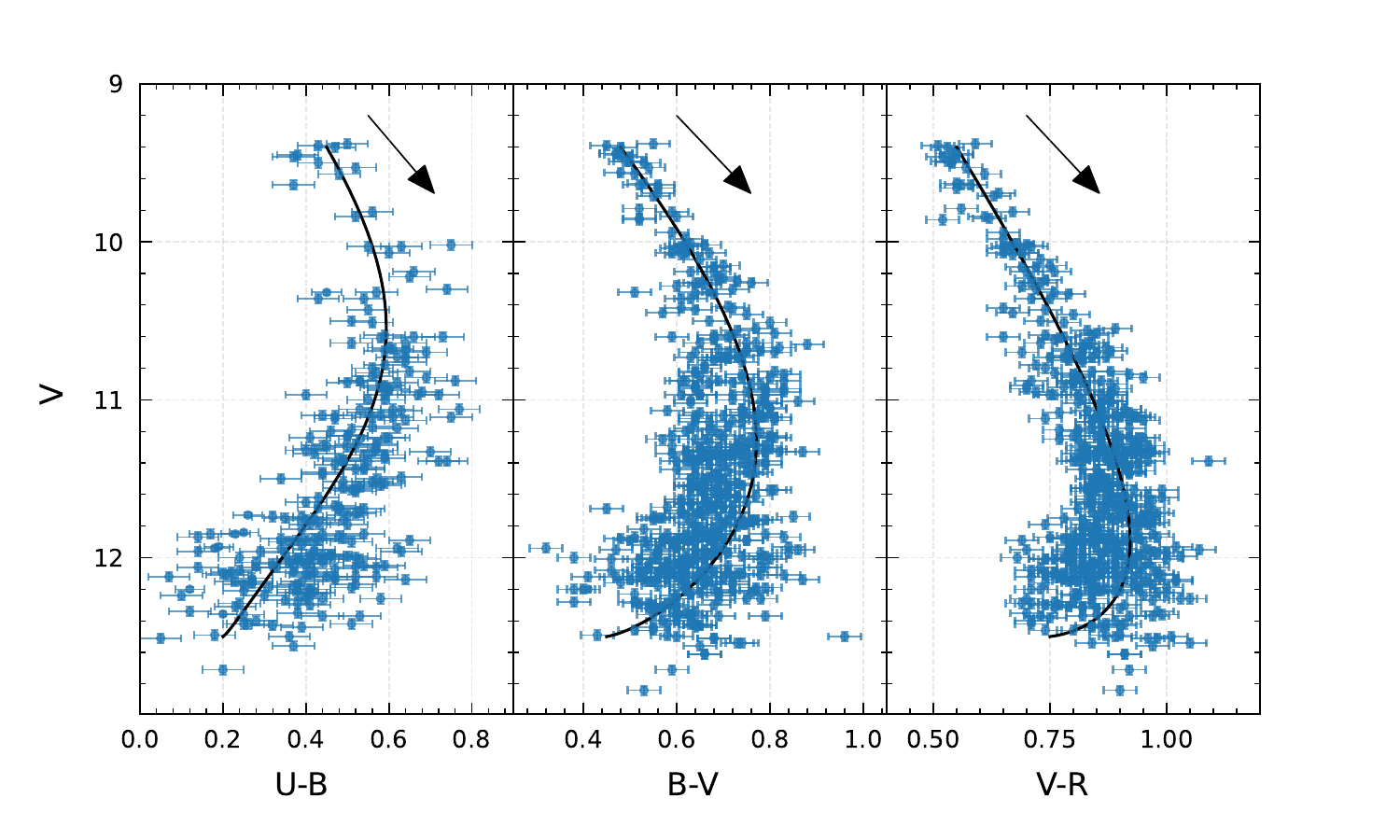}}
\caption[]{Colour-magnitude diagram of KK~Oph in the Johnson $UBVR$ system. 
  The dark line in each panel shows the best fit of our three-component model 
to the data. The arrows indicate the direction of interstellar reddening.}
\label{fig5}
\end{figure*}

The colour--magnitude diagram of KK~Oph is shown in Fig.~\ref{fig5}. The system becomes redder as it fades from its bright state to approximately $V=11.2$, while it becomes bluer again at still fainter magnitudes. Such a reversal is the characteristic ``blueing effect'' observed in UXOR stars. It is naturally explained by the increasing relative contribution of scattered light when the direct stellar radiation is strongly attenuated \citep{Grinin1988,Grinin1991,Grinin1994}. In KK~Oph, the unresolved G-type companion provides an additional, approximately constant, component that may also modify the observed colour trajectory.

For $V<11.2$, the approximately linear relation between $V$ and $B-V$ can be used to estimate the effective extinction slope. Fitting the relation
\[
V = a + R_{V,\mathrm{eff}}(B-V)
\]
gives $R_{V,\mathrm{eff}}=3.6\pm0.2$. This value is larger than the canonical diffuse interstellar value of $R_V\simeq3.1$ \citep[e.g.][]{Gordon2023}, suggesting that the variable circumstellar material has a larger characteristic grain size than typical diffuse interstellar dust.

At maximum observed brightness, $V=9.38$, the colours are approximately $(U-B)=0.45$, $(B-V)=0.48$, and $(V-R)=0.55$. These values are substantially redder than the intrinsic colours expected for an A6V star, $(U-B)_0=0.10$, $(B-V)_0=0.17$, and $(V-R)_0=0.18$ \citep{Johnson1966}. Thus, even the brightest state observed in 1991 does not represent an unobscured view of the primary. The maximum-brightness observations should instead be interpreted as a state of unusually low, but nonzero, circumstellar extinction.

To examine the contribution of the companion, we construct a three-component model consisting of direct light from the primary, direct light from the secondary, and scattered light from the circumstellar environment:
\[
F_\lambda =
F_{\lambda,\mathrm{A}}\,10^{-0.4A_\lambda}
+
F_{\lambda,\mathrm{B}}
+
f_{\mathrm{scat},V}
F_{\lambda,\mathrm{A}}
\left(\frac{\lambda}{\lambda_V}\right)^{-\beta}.
\]
The extinction is parameterized as
\[
A_\lambda=A_V
\left(\frac{\lambda}{\lambda_V}\right)^{-\alpha}.
\]
The model assumes that the companion and the scattered-light normalization remain constant while the extinction toward the primary varies. Because the system is spatially unresolved in our photometric data, the model should not be interpreted as a unique decomposition of the observed flux. It is instead intended to test whether the qualitative colour reversal can be reproduced without invoking intrinsic luminosity changes in the primary.

For the adopted companion magnitude and colours, the best-fitting model has $\alpha=1.0$, $\beta=2.0$, and $f_{\rm scat,V}=0.05$. These fitted parameters should be interpreted with caution. In particular, $\alpha$, $\beta$, $f_{\rm scat,V}$, and the assumed companion flux are not independently well constrained by the broad-band colour--magnitude diagram: a range of parameter combinations can reproduce the observed transition from reddening to blueing. The quoted values should therefore be regarded as an illustrative, first-order decomposition rather than as a unique measurement of the dust opacity law or scattering properties. Nevertheless, the fitted value $\alpha\simeq1$ is broadly compatible with an interstellar-medium-like extinction law, consistent with the presence of small dust grains. By contrast, $\beta$ is an empirical power-law index describing the wavelength dependence of the additional scattered-light component; it should not be interpreted uniquely as a measurement of the scattering phase function or particle-size distribution. Values $\beta>1$ can arise, for example, from a combination of the intrinsic spectrum of the scattered light, the wavelength dependence of the scattering opacity, and the particular geometry and optical depth of the scattering region. The fit indicates that a scattered-light contribution of order five per cent of the unobscured primary flux in the $V$ band is sufficient to produce the observed blueing trend. This estimate is model-dependent, but it demonstrates that only a modest scattered-light fraction is required to reproduce the qualitative colour reversal. 
Our simple model reproduces the main qualitative features of the colour--magnitude diagram: the system first becomes fainter and redder as extinction increases, then approaches a colour reversal when the direct primary light is sufficiently suppressed. The observed decrease in variability amplitude during faint seasons then follows naturally if the total flux approaches a relatively constant floor supplied by scattered light and the secondary.

\section{Discussion and Conclusions}

Over the 48-year time span covered by the available observations, KK~Oph displays complex variability on time-scales from less than one day to decades. The short-term changes, their large amplitudes, their colour correlations, and the blueing observed during faint states are all consistent with UXOR-type variability caused by inhomogeneous circumstellar extinction.

The geometry independently inferred for KK~Oph strengthens this interpretation. Near- and mid-infrared interferometry indicates a circumstellar structure inclined by approximately $70^\circ$ to the line of sight, with a compact hot-dust component at a characteristic radius of approximately $0.44$~AU and a more extended envelope or disk component (Kreplin et al. 2013). Such an inclination allows the observer to view the central star along a line of sight that passes through the elevated atmosphere of the disk without requiring a completely edge-on configuration. Small vertical changes in the disk surface, local clumps, or azimuthal inhomogeneities can consequently produce large changes in the optical extinction.

The inner disk is therefore likely to be geometrically and optically complex. A simple hydrostatic, axisymmetric disk may not be sufficient to describe the observations because the interferometric data indicate both a compact inner emission region and an extended component with polar cavities \citep{Kreplin2013}. The occulting material need not be located at the radius of the dominant near-infrared-emitting region. Instead, the observed extinction may be produced by dust at a range of radii in the disk atmosphere or in a warped transition between the inner disk and the extended envelope.

The physical origin of the material responsible for the short-term UXOR-like events remains uncertain. One possibility is that dust is lifted above the nominal disk plane close to the inner disk, for example through magnetically driven winds, magnetospheric accretion funnels, or a combination of magnetic and thermal support at the inner rim. Such material could provide transient obscuration if it crosses the line of sight. However, whether small dust grains can survive in the hottest regions close to the star is unclear, since the dust sublimation temperature may be reached in the innermost accretion zone. The occulting material may therefore be located somewhat farther out, where the disk atmosphere is cooler, or it may consist of larger aggregates that are more resistant to sublimation. Alternatively, the obscuration could be produced by a thermally puffed-up inner rim, by a warped or eccentric inner disk, or by dust elevated at larger radii in a flared disk atmosphere. At radii of several to tens of au, gravitational perturbations from embedded planets, encounters with massive planetesimals, or the large-scale asymmetries already seen in the submillimetre continuum could plausibly create or maintain vertical structure and azimuthal density variations. The TESS events require projected coherence scales of order $10^{-3}$--$10^{-1}$~au if the material moves at the local Keplerian velocity, but this does not uniquely locate the occulting dust: a given photometric event could be produced by a compact clump close to the star or by a more extended filament crossing the line of sight at a larger radius. The available photometry alone cannot distinguish among these possibilities.

The long-term brightness modulation is more difficult to interpret. The broad minima near MJD 46100, 50200, and 54300 are separated by intervals that are roughly compatible with a period of approximately 4100 days, or 11.2 years. However, the data cover only a small number of cycles, and the sampling is uneven. The proposed period should therefore be regarded as provisional until additional observations establish whether subsequent minima recur at the predicted epochs.

A rotating structure at a radius corresponding to the proposed period of 4100 days would lie at approximately 6~AU, assuming a primary mass of $1.6~M_\odot$ \citep{Fairlamb2015}:
\[
r \simeq
\left(\frac{GM_\star P^2}{4\pi^2}\right)^{1/3}
\simeq 6~{\rm AU}.
\]
This radius is substantially larger than the compact inner-disk scale measured interferometrically. The result disfavors a simple interpretation in which the 11.2-year modulation is caused by a single overdense feature orbiting at the dust sublimation rim. It does not, however, exclude a dynamical connection between the inner disk and material at larger radii. A warp, a slowly precessing disk surface, an eccentric or misaligned inner disk, or a structure associated with the disk--envelope interface could all change the extinction column without requiring the occulting material to orbit exactly at the inner-rim radius.

We therefore suggest that the long-term trend may result from a slow change in the viewing geometry of the inner disk. Precession of a warped circumstellar disk could move the elevated disk atmosphere or the upper part of the puffed-up inner rim into and out of the line of sight. In this interpretation, the short-term events are caused by local clumps and inhomogeneities, whereas the long-term modulation reflects a changing mean orientation or scale height of the obscuring region. The wide companion may contribute to such a process through secular torques, although the projected separation of approximately $260$~AU implies an orbital period of several thousand years. Any direct dynamical forcing by the companion must therefore act through a long-lived disk warp or secular perturbation rather than through the companion's instantaneous orbital motion.

The binary nature of KK~Oph may nevertheless be relevant. The approximate coplanarity between the companion orbit and the primary disk suggests that the disk has retained information about the binary formation process \citep{Kreplin2013}. At the same time, the primary disk shows large-scale asymmetries in submillimetre observations \citep{Panic2021}, demonstrating that its outer structure is not perfectly axisymmetric. Whether these asymmetries are connected to the optical variability is unknown, but they provide a plausible environment in which warps, eccentricities, or azimuthally varying optical depths could develop.

The 1991 bright state can be understood within the same framework. Its colours follow the general colour--magnitude relation, and the short-term variability pattern is not qualitatively different from that observed in other years. The simplest explanation is therefore that the line of sight temporarily encountered a lower average dust column. An intrinsic increase in the primary luminosity cannot be excluded from photometry alone, but it is not required by the available data.

The short-cadence TESS photometry provides an additional constraint on the spatial scale of the material responsible for the UXOR-like variability. Whereas the historical observations generally sample changes on time-scales of weeks to months, the TESS data resolve brightness variations on time-scales of hours to days. If these variations are caused by structures moving across the line of sight with a velocity comparable to the local Keplerian velocity, their characteristic projected transverse scale is approximately
\[
L_\perp \simeq v_\perp t_{\rm var}.
\]
For a primary mass of $1.6\,M_\odot$, the Keplerian velocity is approximately
\[
v_{\rm K}\simeq 46
\left(\frac{r}{1\,{\rm AU}}\right)^{-1/2}
{\rm km\,s^{-1}}.
\]
At the interferometrically inferred inner-disk radius of approximately $0.44$~AU, this corresponds to $v_{\rm K}\simeq65$~km~s$^{-1}$, so that variations on time-scales of several hours to several days imply projected transverse scales of approximately $0.004$--$0.08$~AU. At larger disk radii the inferred scale is somewhat smaller for a given time-scale because the orbital velocity decreases. We therefore interpret the TESS variability as evidence for small-scale structure in the disk atmosphere, with characteristic projected coherence lengths of order $10^{-3}$--$10^{-1}$~AU. However, we caution that these values should not be interpreted as unique physical clump radii, since the observed duration also depends on the occultation geometry, the finite size of the stellar photosphere, the velocity field of the obscuring material, and the possibility that the extinction is produced by filaments or groups of unresolved clumps rather than by isolated bodies.

It is also important to emphasize that not all of the observed variability in KK~Oph needs to be caused by circumstellar extinction. Like other Herbig Ae/Be stars, the primary is expected to experience accretion-driven and disk-related variability, while the G-type companion may contribute its own T~Tauri-like variability. The distinctive UXOR-like behaviour identified here—large, irregular dimmings accompanied by reddening at moderate depths and blueing during the deepest minima—is therefore best interpreted as an extinction-dominated component superimposed on a more general level of young-star variability. The colour--magnitude relation provides the main evidence that extinction is the dominant driver of the largest observed events, but it does not require every small-amplitude fluctuation to have the same origin.

\cite{Cody2025} studied TESS time-domain photometry of a larger sample of Herbig Ae/Be stars. They showed that HAeBes are almost universally variable at optical wavelengths, with $\sim$95\% exhibiting stochastic or quasi-periodic brightness changes on time-scales from minutes to a month, but with a markedly lower incidence of the strictly periodic modulations and deep ``dipper'' fading events that are common in low-mass T~Tauri stars. The dominant light-curve morphology is stochastic, while only $\sim$15\% display quasi-periodic variability, and there is tentative evidence for a change in variability amplitude around $\sim$7~$M_\odot$, consistent with earlier suggestions of different disk or accretion behavior above this mass \citep[e.g.][]{Vioque2022}. These results support a picture in which magnetic starspots are rare on Herbig Ae/Be stars and their inner dust rims lie at larger radii than in lower-mass young stars, so that occultations by compact disk structures are less frequent, while accretion-driven and disk-structure variations still produce strong, largely aperiodic optical variability \citep{Brittain2023,Cody2025}. The stochastic variations seen in the new TESS data on KK~Oph support this earlier picture, although the longer time-scale coverage offered by the archival data included here allows us to draw stronger conclusions on the long-term evolution of the system.

Among the approximately 20--30 UXOR stars monitored over long time intervals in the ESO LTPV and Maidanak ROTOR programmes, KK~Oph is unusual in showing a possible decade-scale modulation superimposed on ordinary UXOR-like variability. Continued observations are especially valuable because they can distinguish a periodic modulation from a sequence of unrelated long-term extinction changes. We encourage coordinated monitoring in $UBVRI$, together with polarimetry and, where possible, spectroscopy of extinction-sensitive lines. Spatially resolved photometry would also be important for separating variability of the Herbig Ae primary from the contribution of the G-type companion.

If the proposed long-term period is correct, observations should be continued through the next predicted maximum and minimum phases. A stable recurrence time, approximately repeatable colour trajectory, and correlated changes in polarization would support a precessing or warped disk interpretation. Conversely, a failure of the modulation to repeat would favour stochastic evolution of the disk atmosphere or episodic changes in the circumstellar dust distribution.

\section*{Acknowledgments}

We thank the observers and archival projects that contributed the photometric measurements used in this work, including the ESO Long Term Photometry of Variables programme, the ROTOR programme, ASAS-3, ASAS-SN, AAVSO, and TESS. We acknowledge the use of data from the AAVSOnet Epoch Photometry Database.


\subsection*{Author contributions}

Mario E. van den Ancker compiled the archival photometry, performed the analysis, prepared the figures, and wrote the manuscript. The python code used to generate some of the plots produced for the manuscript was generated using the Perplexity AI coding assistant. The validation of the thus generated code was done by Mario E. van den Ancker.

\subsection*{Financial disclosure}

None reported.

\bibliography{Wiley-ASNA}%

\end{document}